\documentclass[11pt]{article}

\usepackage[T1]{fontenc}
\usepackage{lmodern}
\usepackage[a4paper,margin=1in]{geometry}
\usepackage{amsmath,amssymb,amsthm,mathtools}
\usepackage[hidelinks]{hyperref}

\newtheorem{theorem}{Theorem}
\newtheorem{lemma}{Lemma}[section]

\theoremstyle{remark}
\newtheorem{remark}[lemma]{Remark}

\newcommand{\FF}{\mathrm{FF}}
\newcommand{\E}{\mathbb{E}}
\newcommand{\Prob}{\mathbb{P}}
\newcommand{\col}{\operatorname{col}}
\newcommand{\FirstFit}{First-Fit}
\newcommand{\ddeg}{\ensuremath{d}-degenerate}
\newcommand{\dind}{\ensuremath{d}-inductive}

\title{The optimality of FirstFit and CBIP online coloring on some graph classes in the random order model}  
\author{
    Yuechuan Xu\footnote{Email: suat25000247@stu.suat-sz.edu.cn},
    Xin Li,
    Yaqiao Li\\
    Shenzhen University of Advanced Technology, China
} 
\date{November 2026}

\begin{document}
\maketitle

\begin{abstract}
    In the online coloring in the random order model, we prove that  FirstFit and CBIP are  optimal (in order of $n$)  on trees and bipartite graphs respectively, just as in the adversarial model. Specifically, we show that any randomized algorithm uses $\Omega(\log n /\log\log n)$ colors on trees and $\Omega(\log n)$ colors on bipartite graphs in the random order model. We also show that FirstFit uses $O(d \log n /\log\log n)$ colors on $d$-inductive graphs. These answer several open questions in previous works.
\end{abstract}

\section{Introduction}\label{sec:introduction}
In online graph coloring, the vertices of an initially unknown finite, simple, undirected graph $G$ are revealed one by one, together with their edges to previously revealed vertices.
An online algorithm must immediately and irrevocably assign each arriving vertex a color different from those of its earlier neighbors.
The goal is to minimize the number $C_{\mathcal A}(G,\pi)$ of colors used by algorithm $\mathcal A$ in arrival order $\pi$.
The competitive ratio compares this cost with the chromatic number $\chi(G)$.
The \FirstFit{} algorithm always assigns the smallest available positive integer.

In the adversarial-order model, the adversary chooses both the graph and the arrival order. Lov{\'a}sz, Saks, and Trotter~\cite{graph_lovasz1989_sublinear} established a competitive ratio of $O(n/\log^*n)$ for general graphs in this model.
Halld{\'o}rsson and Szegedy~\cite{graph_halldorsson1992_lowerbound} proved a lower bound of $\Omega(n/(\log n)^2)$ even for randomized algorithms against an oblivious adversary.

In the random-order model, an adversary fixes an $n$-vertex graph $G$, and its vertices arrive in a uniformly random order $\pi$.
The expectation in $\E[C_{\mathcal A}(G,\pi)]$ is over $\pi$ and, for a randomized algorithm, its internal randomness, sampled independently of $G$ and $\pi$.
We allow the algorithm to know $n$ and the graph class in advance. Throughout, all logarithms are natural.

In this paper, we focus on trees, bipartite graphs, and \dind{} graphs for fixed $d$. A graph $G$ is \dind{} (also called \ddeg{}) if its vertices admit an ordering in which every vertex has at most $d$ later neighbors.
In the reverse of this ordering, \FirstFit{} uses at most $d+1$ colors, so $\chi(G)\le d+1$.
For example, planar graphs are $5$-inductive, and graphs of treewidth at most $w$ are $w$-inductive.
Every tree is both bipartite and $1$-inductive. Below we briefly discuss three open problems on trees, bipartite graphs, and \dind{} graphs in the random order model. 

For trees, Frei et al.~\cite{graph_frei2024_trees} established an $O(\log n/\log\log n)$ expected color bound for \FirstFit{} on trees. Bosek et al.~\cite{graph_bosek2024_forests} showed a matching lower bound for \FirstFit{}. Their work leaves open whether there exists an algorithm that beats \FirstFit{} on trees in the random order model.

For bipartite graphs, Lov{\'a}sz, Saks, and Trotter~\cite{graph_lovasz1989_sublinear} gave the deterministic algorithm CBIP, which uses $2\log_2 n +O(1)$ colors on bipartite graphs in the adversarial model. Later works \cite{bianchi2012online,gutowski2014lower,li2022online} established a matching lower bound $2\log_2 n - O(1)$. 
CBIP assigns an arriving vertex the smallest color absent from the opposite side of its connected component in the graph revealed so far.
Frei et al.~\cite{graph_frei2024_trees} left the random-order performance of CBIP on bipartite graphs open.
Ye et al.~\cite{graph_ye2026_randomorder} specifically asked whether  on bipartite graphs in the random order model CBIP uses $O(\log n/\log\log n)$ colors.

For \dind{} graphs, Irani~\cite{graph_irani1994_inductive} proved that \FirstFit{} uses $O(d\log n)$ colors in every arrival order and, for each fixed $d\ge1$ and all sufficiently large $n$, established a matching lower bound against arbitrary deterministic online algorithms.
Smorodinsky~\cite{graph_smorodinsky2008_inductive} later gave a shorter proof of the upper bound.
Albers and Schraink~\cite[Corollary~8]{graph_albers2017_basic} proved the matching lower bound for randomized algorithms against an oblivious adversary.
Motivated by this optimality, Ye et al.~\cite[Section~5]{graph_ye2026_randomorder} asked whether \FirstFit{} remains asymptotically optimal on \dind{} graphs under random arrival.
They give a path-counting lemma which can be used to prove \FirstFit{} uses $O(\log n /\log \log n)$ on some further graph classes beyond trees. However, that method fails already on $2$-inductive graphs~\cite[Fig.~1]{graph_ye2026_randomorder}.

We resolve all three questions.

\begin{theorem}[A lower bound for trees]\label{thm:tree}
For every sufficiently large $n$ and every online coloring algorithm $\mathcal A$, possibly randomized, there is a connected $n$-vertex tree $T$ with
\begin{equation}\label{eq:treeexp}
\E[C_{\mathcal A}(T,\pi)]\ge\left(\frac12-o(1)\right)\frac{\log n}{\log\log n} = \Omega\left(\frac{\log n}{\log\log n} \right).
\end{equation}
The bound holds even if $\mathcal A$ knows $n$ and is told that the input is a tree, with an error term independent of $\mathcal A$.
\end{theorem}

Together with the $O(\log n/\log\log n)$ upper bound for \FirstFit{} on trees established by Frei et al.~\cite{graph_frei2024_trees}, Theorem~\ref{thm:tree} implies that \FirstFit{} is optimal up to the order on trees.

\begin{theorem}[A lower bound for bipartite graphs]\label{thm:bipartite}
For every $n\ge2$ and every online coloring algorithm $\mathcal A$, possibly randomized, there is a connected $n$-vertex bipartite graph $G$ with
\begin{equation}\label{eq:bipexp}
\E[C_{\mathcal A}(G,\pi)]\ge\frac{\log n}{3\log 6}-\frac56 = \Omega(\log n).
\end{equation}
The bound holds even if $\mathcal A$ knows $n$ and is told that the input is bipartite.
\end{theorem}

Together with the $O(\log n)$ upper bound for CBIP, Theorem~\ref{thm:bipartite} implies that CBIP is optimal up to the order on bipartite graphs.
Yoneda and Yoneda~\cite[Conjectures~25 and~26]{graph_yoneda2026_randomorder} conjectured that a randomized online algorithm can use $O(k\log n)$ colors in expectation on $k$-colorable graphs when $n$ and $k$ are known, and that a randomized online algorithm can achieve competitive ratio $O(\log n)$ on general graphs when $n$ is known.
The hard graphs in Theorem~\ref{thm:bipartite} have chromatic number two, so the logarithmic dependence on $n$ is necessary in both conjectures.

\begin{theorem}[\FirstFit{} upper bound on \dind{} graphs]\label{thm:upper}
For every fixed integer $d\ge1$ and every $n$-vertex \dind{} graph $G$,
\begin{equation}\label{eq:expectation}
 \E[C_{\FF}(G,\pi)] \le \bigl(d+1+o_d(1)\bigr)\frac{\log n}{\log\log n} = O\left(d \cdot \frac{\log n}{\log\log n} \right).
\end{equation}
\end{theorem}

Every tree is \dind{} for $d\ge1$, so Theorem~\ref{thm:tree} gives a matching lower bound in order of growth for each fixed $d$.
Thus, among all online algorithms, \FirstFit{} achieves the optimal order $\Theta_d(\log n/\log\log n)$ for the worst-case expected number of colors on \dind{} graphs.

\subsection{Proof overview}
\label{subsec:proof_overview}

\paragraph{Tree lower bound.} We adapt the root color-set approach of Albers and Schraink~\cite[Lemma~4]{graph_albers2017_basic} to construct recursive distributions on forests.
Independent hidden choices of whether to join certain roots force larger root palettes with high probability while preserving the forest structure.
The main challenge is to make this construction work under uniformly random arrival orders.
We represent the arrival order using independent arrival clocks and analyze isolated prefixes, allowing the inductive guarantee to be applied to subgraphs despite the algorithm's global state.
Finally, we connect the constructed forests into trees without losing the lower-bound guarantee.

\paragraph{Bipartite lower bound.}
We retain the recursive attachment rule and replace each connector by a bag of independent vertices with identical neighbors.
The bags grow geometrically with depth. At each internal node, the first vertex of its bag arrives before the final joining vertex and all vertices in ancestor bags with probability bounded below by a constant.
On this event, averaging over the hidden attachment bit gives a constant gain over the mean of the two child palette sizes.
The size grows only exponentially with depth, yielding a logarithmic lower bound.

\paragraph{\FirstFit{} upper bound on \dind{} graphs.} We overcome the limitation of undirected path counting by exploiting a bounded-outdegree
orientation.
Every \dind{} graph admits an orientation with maximum outdegree at most $d$.
Fix such an orientation independently of the arrival permutation.
We show that, for every integer $r\ge 1$, if \FirstFit{} uses a color greater than $(d+1)(r-1)$, then the orientation contains a directed path on $r$ vertices appearing in increasing arrival order.
There are at most $nd^{r-1}$ candidate paths, and each fixed path is increasing with probability $1/r!$.
This yields a factorially decaying tail bound, from which the expected color bound follows.

\section{A Lower Bound for Trees}\label{sec:lower}
We establish a distributional lower bound on trees against arbitrary online coloring algorithms, including randomized ones.
\subsection{Arrival clocks and isolated prefixes}\label{sec:clocks}
Assign to each vertex $v$ an independent uniform clock $U_v\sim\mathrm{Unif}[0,1]$, and reveal vertices in increasing clock order.
The clocks are i.i.d.\ and continuous, so all arrival orders are equally likely.
We may also reveal $U_v$ to the algorithm upon the arrival of $v$, as this only gives the algorithm more information.
The graph-construction bits, arrival clocks, and the algorithm's internal randomness are mutually independent.
The vertex labels are fixed in advance, and any designated roots used in the construction are not revealed to the algorithm.

We use the following simulation observation.
Fix $t\in[0,1]$ and a random gadget $H$. Its \emph{outside data} consist of the construction bits and clocks external to $H$, sampled independently of its own bits and clocks.
By the \emph{outside input} through time $t$, we mean the time-stamped arrivals of outside vertices, with their labels, clocks, and edges to previously arrived outside vertices. Their colors are computed by the algorithm.
For fixed outside data, call the prefix of $H$ through $t$ \emph{isolated} if every realization of its internal bits and clocks gives the same outside input through $t$ and reveals no edge between $H$ and the outside by $t$.

For an isolated prefix, any global online coloring algorithm induces a valid online strategy on $H$ through time $t$.
Fix the global algorithm's internal randomness. When a vertex of $H$ arrives at time $u\le t$, first feed all unprocessed outside arrivals with clocks below $u$ to the same global algorithm in clock order, letting it assign their colors and update its state. Then feed it the arriving vertex and its revealed edges, and return its color.
By induction on the merged arrivals, the simulated history agrees with the global history at each such vertex. The simulation uses only the revealed input from $H$ and the fixed outside data.
After time $t$, the strategy can be extended to a complete online coloring strategy on $H$ by assigning fresh colors.
The strategy may take the fixed outside data, global input size, and an independent initial state as parameters. Thus uniform bounds on events determined by the gadget, its clocks, and its colors through $t$ apply in the global run.

\subsection{The recursive forest construction}\label{sec:recursion}
Fix an integer $k\ge2$, and set
\begin{equation}\label{eq:params}
M=128k^2,\qquad \delta=\frac{1}{2k},\qquad t_j=j\delta\quad(1\le j\le k), \qquad \mu=M\delta=64k.
\end{equation}
With $t_0=0$, the intervals $(t_{j-1},t_j]$ partition $(0,1/2]$.

A \emph{gadget} is a pair $(F,R)$ in which $F$ is a forest on a fixed labeled vertex set and $R$ contains exactly one designated root of each component of $F$. We recursively define a
distribution $D_j$ on gadgets for $1\le j\le k$. Both $D_j$ and the number $N_j$ of vertices in a gadget depend on the fixed target $k$.
For $j=1$ a gadget sampled from $D_1$ consists
of $M$ isolated vertices, all designated as roots.
For $j\ge2$, construct $M$ independent parts.
For each $i\in[M]$, independently sample two gadgets $(F_i^L,R_i^L)$ and $(F_i^R,R_i^R)$ from $D_{j-1}$ on disjoint, fixed label sets, together with an independent fair bit $B_i$. Add a new vertex $x_i$, and proceed according to $B_i$:
\begin{itemize}
    \item If $B_i=0$, leave $x_i$ isolated and set the roots of part $i$ to $R_i^L\cup R_i^R\cup\{x_i\}$.
    \item If $B_i=1$, join $x_i$ to every vertex of $R_i^L$ and set the roots of part $i$ to $R_i^R\cup\{x_i\}$.
\end{itemize}
The distribution $D_j$ is obtained by taking the disjoint union of these $M$ parts, with the designated roots given by the union of their root sets.

Every gadget $(F,R)\sim D_j$ remains a forest with exactly one designated root per component.
Indeed, when $B_i=1$, the vertex $x_i$ joins distinct components of $F_i^L$ into a single tree, while the components of $F_i^R$ remain unchanged.
The number $N_j$ of vertices is deterministic and satisfies
\begin{equation}\label{eq:Nj}
N_1=M,\qquad N_j=2MN_{j-1}+M =M\sum_{h=0}^{j-1}(2M)^h \le(2M)^j \quad (2\le j\le k).
\end{equation}

Write $\col(v)$ for the color assigned to $v$ by the current strategy. For a vertex set $S$, let
\[
P_t(S)=\{\col(v):v\in S,\ U_v\le t\}
\]
denote the set of colors assigned to vertices of $S$ that have arrived by time $t$.
\begin{lemma}[Many root colors]\label{lem:roots}
For every online coloring strategy, possibly randomized, and every $1\le j\le k$, a gadget $(F,R)\sim D_j$ satisfies
\begin{equation}\label{eq:rootpalette}
\Prob\bigl[\,|P_{t_j}(R)|<j\,\bigr]\le\varepsilon_j,
\end{equation}
where, with $q=e^{-\mu/8}=e^{-8k}$,
\begin{equation}\label{eq:recurrence}
\varepsilon_1=q,\qquad \varepsilon_j=8\varepsilon_{j-1}+2q.
\end{equation}
In particular, $\varepsilon_j\le e^{-5k}$ for every $j\le k$. Inequality~\eqref{eq:rootpalette} also holds conditional on any fixed outside data for which the gadget's prefix through $t_j$ is isolated in the sense of Subsection~\ref{sec:clocks}.
\end{lemma}
The probability in \eqref{eq:rootpalette} is over the gadget's construction bits and clocks and, for a randomized strategy, its internal randomness.
\begin{proof}
Fix the strategy's internal randomness and any outside data giving an isolated prefix. We induct on $j$.
For $j=1$, $|P_{t_1}(R)|<1$ precisely when all $M$ clocks exceed $\delta$. The probability is $(1-\delta)^M\le e^{-\mu}\le q=\varepsilon_1$.
Now let $j\ge2$. Call an index $i$ \emph{eligible} when $U_{x_i}\in(t_{j-1},t_j]$, and let $I$ be the set of eligible indices and $Z=|I|$. The indicators are independent Bernoulli($\delta$), so $\E Z=\mu$ and, by Chernoff,
\begin{equation}\label{eq:chernoff}
\Prob[Z<\mu/2]\le e^{-\mu/8}=q.
\end{equation}
Set $S_i^L=P_{t_{j-1}}(R_i^L)$, $S_i^R=P_{t_{j-1}}(R_i^R)$.
Call $i$ good when both palettes have at least $j-1$ colors.
Eligibility depends only on the clock of $x_i$. For either child, fix all construction bits and clocks outside that child at values for which $i\in I$. Within the current gadget the only possible edges leaving the child go to $x_i$, which is unseen by $t_{j-1}$. The sibling and the other parts give the same outside input through $t_{j-1}$ for every realization of the child, and the current gadget's isolation fixes its own outside input and excludes any revealed edge across its boundary.
Thus the child's prefix is isolated through $t_{j-1}$. Its internal bits and clocks retain their original law. Applying the induction hypothesis and averaging over the fixed data conditional on $i\in I$ gives
\[
\Prob\bigl[\,|S_i^L|<j-1\mid i\in I\,\bigr] \le\varepsilon_{j-1},\qquad
\Prob\bigl[\,|S_i^R|<j-1\mid i\in I\,\bigr] \le\varepsilon_{j-1}.
\]
By the union bound,
\begin{equation}\label{eq:notgood}
\Prob\bigl[\,i\text{ is not good}\mid i\in I\,\bigr]\le2\varepsilon_{j-1}.
\end{equation}
Let $W$ be the number of eligible indices that are not good. By linearity of expectation and \eqref{eq:notgood}, $\E[W]\le2M\delta\varepsilon_{j-1}=2\mu\varepsilon_{j-1}$, and Markov's inequality gives
\begin{equation}\label{eq:markov}
\Prob[W>\mu/4]\le8\varepsilon_{j-1}.
\end{equation}
Thus, except with probability at most $q+8\varepsilon_{j-1}$, at least $\mu/4$ eligible indices are good.

We now expose, for the analysis, all clocks and all construction bits except the $B_i$ with $i\in I$.
Since $I$ is determined by the clocks, these bits remain independent and fair.
For each $i\in I$, the edges controlled by $B_i$ within the current gadget are not revealed by $t_{j-1}$, since $x_i$ has not arrived. Although $B_i$ may also affect edges to higher-level gadgets through the designated roots, these edges are not revealed by $t_{j-1}$ under the isolation condition.
Since root designations are hidden, varying the unexposed bits leaves the revealed history through $t_{j-1}$ unchanged. The exposed child construction bits determine the child root sets, so the good indices and their palettes $S_i^L,S_i^R$ are fixed.
Fix a good index $i\in I$.
If $|S_i^L\cup S_i^R|\ge j$, then $B_i=0$ already leaves $j$ colors on the roots at time $t_{j-1}$.
Otherwise the palettes have size at least $j-1$ and union size below $j$, hence coincide in $j-1$ colors.
If $B_i=1$, properness forces $x_i$ to receive a color outside this set, while the right roots retain the original $j-1$ colors.
Hence one value of $B_i$ forces $|P_{t_j}(R)|\ge j$, whatever the algorithm does after time $t_{j-1}$.
Let $g$ be the number of good eligible indices. Given the exposed data, failure requires all $g$ indices to miss their respective favorable bit values, so its conditional probability is at most $2^{-g}$. When $g\ge\mu/4$, this is at most $2^{-\mu/4}\le q$.
Therefore
\[
\Prob\bigl[|P_{t_j}(R)|<j\bigr]\le8\varepsilon_{j-1}+q+2^{-\mu/4}\le8\varepsilon_{j-1}+2q.
\]
The recurrence and $\varepsilon_1=q$ give, since $\varepsilon_{j-1}\ge q$ and $\ln10<3$,
\[
\varepsilon_j\le10^{j-1}q\le10^{k-1}e^{-8k}\le e^{-5k}\qquad(j\le k).
\]
Uniformity over the outside data is preserved at every step, and averaging over the algorithm's internal randomness preserves the bound.
\end{proof}
\begin{remark}\label{rem:conditioning}
Eligibility restricts only the parent clock $U_{x_i}$ to $(t_{j-1},t_j]$. The clocks within the child retain their independent uniform laws when we apply the induction hypothesis. No recursive subgraph is required to arrive in level order.
\end{remark}
\subsection{Connected trees and arbitrary input sizes}\label{sec:trees}
\begin{proof}[Proof of Theorem~\ref{thm:tree}]
We first show that for every integer $k\ge2$ there is a distribution on trees of size
\[
n_k=1+k(N_k+1)\le1+k\bigl((256k^2)^k+1\bigr)
\]
such that every randomized online coloring algorithm $\mathcal A$ satisfies
\begin{equation}\label{eq:tree}
\Prob\bigl[C_{\mathcal A}(T,\pi)\ge k\bigr]\ge1-2^{-k}-k e^{-5k}.
\end{equation}
The probability is over the tree $T$, its uniform random order $\pi$, and the internal randomness of $\mathcal A$.

Take $k$ independent gadgets $(F^{(i)},R^{(i)})\sim D_k$. Add $z_i$ adjacent to all roots of $R^{(i)}$; since $R^{(i)}$ meets every component once, $F^{(i)}\cup\{z_i\}$ is a tree. Add $y$ adjacent to all $z_i$. The result is a connected tree on $kN_k+k+1=n_k$ vertices. By \eqref{eq:Nj}, $n_k\le1+k((256k^2)^k+1)$.
Call $i$ late if $U_{z_i}>t_k=1/2$. Each $i$ is late with probability $1/2$, independently. Fix the outside data of $F^{(i)}$ with $U_{z_i}>t_k$. The outside input through $t_k$ is fixed, and every edge leaving $F^{(i)}$ goes to the unseen $z_i$, whatever the internal root set. Thus the prefix is isolated. Applying Lemma~\ref{lem:roots} with $j=k$ and averaging over the outside data conditional on $i$ being late gives
\[
\Prob\bigl[\,|P_{t_k}(R^{(i)})|<k\ \big|\ i\text{ late}\,\bigr]\le e^{-5k}.
\]
If a late gadget has $k$ root colors by $t_k$, the algorithm has used at least $k$ colors by time $t_k$. The union bound gives
\[
\begin{aligned}
\Prob\bigl[C_{\mathcal A}(T,\pi)<k\bigr] &\le \Prob[\text{no late copy}]\\
&\quad+\sum_{i=1}^{k}
\Prob\bigl[U_{z_i}>t_k,\, |P_{t_k}(R^{(i)})|<k \bigr]\\
&\le 2^{-k}+ke^{-5k}.
\end{aligned}
\]
For $n\ge n_k$, add $n-n_k$ leaves at $y$. These leaves are adjacent only to $y$, so no new edge leaves any gadget $F^{(i)}$.
Since the bound in Lemma~\ref{lem:roots} is uniform over the outside input and the global input size, the isolation argument and the probability bound in \eqref{eq:tree} remain valid for the padded distribution.
For large $n$, choose the largest $k$ with $n_k\le n$.
For the size estimate, write
$M_\ell=128\ell^2$ and $Q_\ell=2M_\ell=256\ell^2$.
By \eqref{eq:Nj},
\[
\frac12 Q_k^k
=M_kQ_k^{k-1}
\le N_k\le Q_k^k.
\]
Consequently,
\[
n_k=\Theta(kQ_k^k),
\qquad
\log n_k=2k\log k+O(k).
\]
Moreover,
\[
\begin{aligned}
\frac{n_{k+1}}{n_k}
&=O\left(
Q_{k+1}
\left(\frac{Q_{k+1}}{Q_k}\right)^k
\right)\\
&=O(k^2),
\end{aligned}
\]
since $Q_{k+1}/Q_k=(1+1/k)^2$.
Thus, for the largest $k$ satisfying $n_k\le n$,
\[
\log n=\log n_k+O(\log k)
=2k\log k+O(k).
\]
It follows that
\[
k=\left(\frac12+o(1)\right)
\frac{\log n}{\log\log n}.
\]
Fix an algorithm $\mathcal A$ in the random-order model. Conditional on the tree $T$, the order $\pi$ is uniform and independent of the algorithm's internal randomness. The success probability in \eqref{eq:tree} for the padded distribution is the average over $T$ of $\Prob[C_{\mathcal A}(T,\pi)\ge k\mid T]$. Thus some fixed $n$-vertex tree $T$ satisfies
\[
\Prob\bigl[C_{\mathcal A}(T,\pi)\ge k\bigr]\ge1-2^{-k}-k e^{-5k}.
\]
Since $C_{\mathcal A}(T,\pi)\ge0$,
\[
\E[C_{\mathcal A}(T,\pi)]\ge k\,\Prob\bigl[C_{\mathcal A}(T,\pi)\ge k\bigr]
\ge k\bigl(1-2^{-k}-k e^{-5k}\bigr)
=\left(\frac12-o(1)\right)\frac{\log n}{\log\log n}.
\]
\end{proof}

\section{A Lower Bound for Bipartite Graphs}\label{sec:bipartite}
We adapt the attachment rule of Subsection~\ref{sec:recursion} by replacing a connector vertex with a set of independent vertices. The size of each set depends on its depth in the recursion.

\subsection{The recursive construction}
Fix an integer $D\ge0$ and index the construction by a complete rooted binary tree of height $D$, with root $u_0$ at depth zero. At each node $u$ of depth $h$ place an independent set $X_u$ of $3^h$ vertices, called a bag.
In the graph constructed below $u$, we designate a set $R_u$ that is a union of bags. For a leaf $u$, set $R_u=X_u$.
At an internal node $u$ with children $\ell$ and $r$, take the disjoint union of their graphs, add $X_u$, and sample an independent fair bit $B_u$.
\begin{itemize}
    \item If $B_u=0$, add no edges and set $R_u=X_u\cup R_\ell\cup R_r$.
    \item If $B_u=1$, join every vertex of $X_u$ to every vertex of $R_\ell$ and set $R_u=X_u\cup R_r$.
\end{itemize}
Finally, add a vertex $z$ adjacent to every vertex of $R_{u_0}$. The labels and bag memberships are fixed in advance. The bits and root designations are hidden from the algorithm.

Identify the vertices of each bag with a single vertex to form a quotient graph, retaining one edge for every adjacent pair of bags.
Before $z$ is added, the quotient graph below every node $u$ is a forest, and the bags in $R_u$ correspond to exactly one quotient vertex in each component.
This holds at a leaf, and at an internal node with $B_u=0$ we take a disjoint union of the two forests and a new isolated vertex.
When $B_u=1$, the vertex for $X_u$ joins the designated vertex of each left component. The merged component is a tree with the vertex for $X_u$ as its designation, and the right components retain their designations.
Thus adding $z$ makes the quotient graph a tree. The input graph is obtained from this tree by replacing each vertex with a nonempty independent set and each edge with all edges between the corresponding sets. It is therefore connected and bipartite.

The number of vertices is
\begin{equation}\label{eq:bip-size}
m_D=1+\sum_{h=0}^{D}2^h3^h=1+\frac{6^{D+1}-1}{5}.
\end{equation}
For a given $n\ge2$, let $D$ be the largest integer with $m_D\le n$, and add $n-m_D$ leaves adjacent only to $z$. The resulting distribution $\mathcal D_n$ is supported on connected bipartite $n$-vertex graphs of the same form.

\subsection{Growth of the root palettes}
Use the independent arrival clocks $U_v$ from Subsection~\ref{sec:clocks}. For each node $u$, let $T_u=\min_{v\in X_u}U_v$ and set
\[
H_u=\min\bigl(\{U_z\}\cup\{T_w:w\text{ is a strict ancestor of }u\}\bigr).
\]
Write $P_u=P_{H_u}(R_u)$ using the palette notation from Subsection~\ref{sec:recursion}.
Since clocks are distinct and $H_u$ is the clock of a vertex outside the subtree indexed by $u$, $P_u$ consists of the designated colors assigned strictly before $H_u$.
The two children of $u$ have cutoff $\min(H_u,T_u)$.

\begin{lemma}[Expected palette growth]\label{lem:bip-palette}
For every internal node $u$ with children $\ell,r$,
\[
\E|P_u|\ge \frac{\E|P_\ell|+\E|P_r|}{2}
             +\frac12\Prob[T_u<H_u].
\]
\end{lemma}

\begin{proof}
Condition on all clocks, the internal randomness of $\mathcal A$, and all construction bits except $B_u$.
Changing $B_u$ can affect edges added at $u$, at a strict ancestor through changes in the designated sets, or at $z$.
Each affected edge has an endpoint in $X_u$, in an ancestor's bag, or at $z$, so it cannot be revealed strictly before $\min(H_u,T_u)$.
The entire revealed history before this cutoff, including the algorithm's color choices, is therefore the same for both values of $B_u$.
The child designations are fixed as well, so the palettes $L=P_\ell$ and $R=P_r$ are fixed while $B_u$ remains fair.

For $B_u=0$, the parent palette contains $L\cup R$, and for $B_u=1$, it contains $R$. These cases give lower bounds of $|L|$ and $|R|$, respectively.
If $T_u<H_u$ and $R\setminus L$ is nonempty, the first lower bound increases to $|L|+1$.
If $T_u<H_u$ and $R\subseteq L$, consider the first vertex of $X_u$ when $B_u=1$.
It arrives at time $T_u$ and has an earlier neighbor of every color in $L$, so its color lies outside $L$ and hence outside $R$.
Since $X_u\subseteq R_u$ and $T_u<H_u$, the second lower bound increases to $|R|+1$.
Averaging over the fair bit and then over the conditioned data proves the inequality.
\end{proof}

\begin{proof}[Proof of Theorem~\ref{thm:bipartite}]
At depth $h$, the earliest arrival among $z$ and the bags on the path from $u_0$ to $u$ is equally likely to be any vertex in their union. It lies in $X_u$ with probability
\[
\Prob[T_u<H_u]=\frac{3^h}{1+\sum_{j=0}^{h}3^j}
              =\frac23\left(1-\frac{1}{3^{h+1}+1}\right).
\]
Let $p_h$ be the mean of $\E|P_u|$ over the $2^h$ nodes at depth $h$.
Averaging Lemma~\ref{lem:bip-palette} over depth $h$ gives
\[
p_h\ge p_{h+1}+\frac13\left(1-\frac{1}{3^{h+1}+1}\right)
\qquad(0\le h<D).
\]
The root palette is a subset of all colors used. Summing the inequalities and using $p_D\ge0$, we obtain
\[
\E_{G\sim\mathcal D_n}\!\left[\E\bigl[C_{\mathcal A}(G,\pi)\mid G\bigr]\right]
\ge p_0\ge\frac{D}{3}-\frac13\sum_{h=0}^{D-1}\frac1{3^{h+1}+1}
\ge\frac{D}{3}-\frac16,
\]
where the last inequality follows from $\sum_{h\ge0}3^{-(h+1)}=1/2$.
By the choice of $D$ and \eqref{eq:bip-size}, $n<m_{D+1}<6^{D+2}$, so $D>\log n/\log6-2$.
The expected color count is consequently at least $\log n/(3\log6)-5/6$.
Conditional on $G$, the clocks induce a uniform permutation $\pi$, and the algorithm's internal randomness is independent of both $G$ and $\pi$.
Averaging over $G\sim\mathcal D_n$ therefore gives a fixed connected bipartite graph satisfying \eqref{eq:bipexp}.
\end{proof}

\section{The performance of \FirstFit{} on \dind{} graphs}\label{sec:upper}
Fix an ordering of the vertices of an $n$-vertex \dind{} graph $G$ in which every vertex has at most $d$ later neighbors. Before sampling $\pi$, orient every edge toward the later endpoint in this ordering. The resulting orientation $\vec G$ has maximum outdegree at most $d$, and \FirstFit{} need not know it.
We call a directed path $v_1\to\cdots\to v_r$ \emph{increasing} if $v_1,\ldots,v_r$ appear in this order in $\pi$. Throughout, a path on $r$ vertices has $r-1$ edges.

\begin{lemma}[Directed witness]\label{lem:witness}
For every integer $r\ge1$, if \FirstFit{} assigns some vertex a color greater than $(d+1)(r-1)$, then $\vec G$ contains an increasing directed path on $r$ vertices.
\end{lemma}

\begin{proof}
Let $c(v)$ be the \FirstFit{} color of $v$.
Whenever $c(v) \ge d+2$, the colors
\[
c(v) - (d+1), c(v)-d, \dots,c(v)-1
\]
must occur on $d+1$ distinct neighbors that arrived before $v$.
Since $v$ has outdegree at most $d$, one of these neighbors, say $w$, satisfies $w \to v$ and
\[
c(w) \ge c(v) - (d+1).
\]
Starting from a vertex of color at least $(d+1)(r-1)+1$, we may repeat the step $r-1$ times. At each step, the color decreases by at most $(d+1)$, and the arrival time strictly decreases. Thus, all $r$ vertices are distinct. Reversing the sequence yields a directed path whose vertices appear in increasing arrival order.
\end{proof}

\begin{proof}[Proof of Theorem~\ref{thm:upper}]
Let $L$ be the maximum number of vertices in an increasing
directed path.
There are at most $nd^{r-1}$ directed paths on $r$ vertices: choose the initial vertex in at most $n$ ways and each next vertex in at most $d$ ways. A fixed directed path on $r$ distinct vertices is increasing with probability $1/r!$.
The union bound and Lemma~\ref{lem:witness} give, for every integer $r\ge1$,
\begin{equation}\label{eq:tail}
 \Prob\!\left[C_{\FF}(G,\pi)>(d+1)(r-1)\right]
 \le\Prob[L\ge r]\le\min\left\{1,\frac{nd^{r-1}}{r!}\right\}.
\end{equation}

Applying Lemma~\ref{lem:witness} with
$r=L+1$, we obtain $C_{\FF}(G,\pi)\le(d+1)L$ for every arrival order.
Fix $\varepsilon>0$, and set
\[
 r_0=\left\lceil (1+\varepsilon)
 \frac{\log n}{\log\log n}\right\rceil.
\]
By the tail-sum formula and the path-counting estimate,
\begin{align}
\E[L]
&= \sum_{r=1}^{\infty}\Prob(L\ge r) \notag\\
&= \sum_{r=1}^{r_0}\Prob(L\ge r) + \sum_{r=r_0+1}^{\infty}\Prob(L\ge r) \notag\\
&\le r_0+ \sum_{r=r_0+1}^{\infty} \min\left\{1,\frac{nd^{r-1}}{r!}\right\} \notag\\
&\le r_0+\sum_{r=r_0+1}^{\infty} \frac{nd^{r-1}}{r!}.
\label{eq:EL}
\end{align}
For fixed $d$, Stirling's formula gives $nd^{r_0}/(r_0+1)!=n^{-\varepsilon+o(1)}$.
The ratio between consecutive summands is $d/(r+1)$, so the tail sum in \eqref{eq:EL} is $o(1)$.
Consequently,
\[
 \E[C_{\FF}(G,\pi)]
 \le(d+1)\left((1+\varepsilon)
 \frac{\log n}{\log\log n}+O(1)\right).
\]
Since $\varepsilon>0$ was arbitrary, \eqref{eq:expectation} follows.
\end{proof}

\noindent\textbf{Declaration of AI Usage.}
The authors used OpenAI's ChatGPT to assist with
mathematical exploration, proof checking, and
manuscript preparation. The authors take full
responsibility for the correctness and content
of this paper.

\bibliographystyle{alpha}
\bibliography{references}

\end{document}